\documentclass[conference,9pt]{IEEEtran}

\usepackage{cite}
\usepackage{amsmath}
\usepackage{amssymb}
\usepackage{soul}
\usepackage{graphicx}
\usepackage{tikz}
\usetikzlibrary{arrows.meta,positioning,fit,backgrounds}
\usepackage{booktabs}
\usepackage{multirow}
\usepackage{array}
\usepackage[hyphens]{url}
\usepackage{xcolor}
\usepackage{colortbl}
\usepackage[hidelinks]{hyperref}

\definecolor{ratioup}{HTML}{087A08}
\definecolor{ratiodown}{HTML}{C2560A}
\definecolor{rowgray}{gray}{0.92}

\soulregister\cite7
\soulregister\ref7
\soulregister\eqref7
\soulregister\mn7
\soulregister\at7
\soulregister\cmark7

\usepackage{pifont}
\newcommand{\cmark}{\ding{52}}

\newcommand{\mn}[1]{\textcolor{blue}{Nazzal: #1}}
\newcommand{\at}[1]{\textcolor{purple}{Ahmad: #1}}
\graphicspath{{figures/}}

\begin{document}

\title{ToolHammer: Hijacking Agentic AI Tool-Calls via Rowhammer}

 \author{
    \IEEEauthorblockN{
        Ahmad Tahmasivand\textsuperscript{1} \quad \quad
        Mahmoud Nazzal\textsuperscript{2} \quad \quad
        Chongzhou Fang\textsuperscript{3} \quad \quad    
        Khaled N. Khasawneh\textsuperscript{1} 
        }\\
        \IEEEauthorblockA{
        \textsuperscript{1}George Mason University, Fairfax, VA, USA - Email: \{atahmasi, kkhasawn\}@gmu.edu}
        \textsuperscript{2}Old Dominion University, Norfolk, VA, USA - Email: mnazzal@odu.edu\\
        \textsuperscript{3}Rochester Institute of Technology, Rochester, USA - Email: cxfeec@rit.edu
        }

\maketitle

\begin{abstract}
An LLM agent can be compromised through its model or through its tool calls. Existing Rowhammer attacks corrupt only the model and need its internals in host memory. Closed-source API agents keep the model remote, yet their framework still stores tool endpoints in host memory. We propose \texttt{ToolHammer}, which flips one bit in an endpoint's hostname to redirect tool calls to an attacker-registered domain. In a web-search tool calling case study, this domain alters the real engine's results before relaying them. Across three frameworks, two models, and four benchmarks, \texttt{ToolHammer} yields attacker-chosen answers on 90.2\% of targeted tasks and executes attacker code on 72.6\% while keeping task accuracy near its clean level. Agent security must therefore cover the framework.
\end{abstract}

\begin{IEEEkeywords}
Rowhammer, bit-flip attacks, LLM agents, agent frameworks, tool-call hijacking, bitsquatting, hardware security, prompt injection.
\end{IEEEkeywords}

\section{Introduction}
\label{sec:intro}

\par Large language model (LLM) agents complete multi-step tasks by calling external tools, such as web search, code interpreters and third-party APIs. In the ReAct loop~\cite{yao2023react}, the model selects a tool and its arguments. A local software layer, the \emph{agent framework}, then maps that selection to a concrete endpoint, issues the call, and returns the response as the model's next observation. An attacker can therefore hijack an agent's behavior at two points: the model that selects the tool, or the tool call that the framework executes. At the hardware level, prior work has targeted only the model. Rowhammer flips bits in a victim row when its neighboring rows are accessed repeatedly~\cite{kim2014flipping}, and bit-flip attacks use such faults to corrupt the weights or serving state of a locally hosted model~\cite{yao2020deephammer,coalson2024prisonbreak,wang2026flipagent}. These attacks assume that the model resides in the attacked host's memory. However, most agents reach a proprietary model through a remote API, so its weights never enter local memory. The tool side of the agent therefore needs its own analysis, because it stays local: the framework keeps every tool endpoint in host DRAM for the life of a long-running process. Rowhammer can flip bits in that memory despite error correction on DDR4~\cite{kamadan2025eccfail} and in-DRAM mitigations on DDR5~\cite{meyer2026phoenix}. Therefore, there is a need to investigate whether a flip in a stored tool endpoint can hijack the agent, and what such a hijack would let an attacker do.

\par \textbf{Prior art and limitations.} Three lines of prior work relate to the above-mentioned tool-endpoint hijacking, but each covers only part of it. Agent-security research studies the content an agent reads. Indirect prompt injection hides instructions in retrieved data~\cite{greshake2023indirect}, and AgentDojo benchmarks such attacks and their defenses~\cite{debenedetti2024agentdojo}. Yet these works treat the host as trusted, and surveys give hardware faults little attention~\cite{deng2025agentsunderthreat}; IsolateGPT, for example, assumes that the system hosting the LLM is uncompromised~\cite{wu2025isolategpt}. Bit-flip research drops that assumption, but its attacks and defenses~\cite{zhou2024dnndefender,tahmasivand2025lmfix,karamat2026bitflipscope} corrupt or protect the model, which a remote-API agent does not hold (Section~\ref{sec:bfa}). Bitsquatting work comes closest: a flipped bit in a stored hostname can redirect requests to another domain~\cite{dinaburg2011bitsquatting,nikiforakis2013bitsquatting}. Those flips, however, occur naturally and at random, so the attacker can only register neighboring domains and wait. None of these works considers an attacker who induces the flip in an agent's tool endpoint and then answers the agent's tool calls. We propose addressing this gap by targeting tool calls in agent frameworks, using search-engine tool calls as a case study to evaluate the impact of such attacks.

\par \textbf{Challenges.} Inducing such a flip and exploiting it is not straightforward, for three reasons. First, although bit flips can occur in either direction, 0 to 1 flips are much rarer and harder to induce~\cite{luo2025revisiting}. We therefore assume only 1 to 0 flips, requiring the attacker to place the target data in a susceptible cell. The corrupted hostname must therefore be a domain the attacker can register, reachable by one flip in the available direction. Second, a redirected call would seem to fail at the transport layer, because the client validates a TLS certificate against the hostname it contacts. Third, an attack that lowers the agent's task accuracy is easy to notice, so the hijack must keep accuracy near its clean level.

\par
\begin{figure}[t]
  \centering
  \includegraphics[width=0.99\columnwidth]{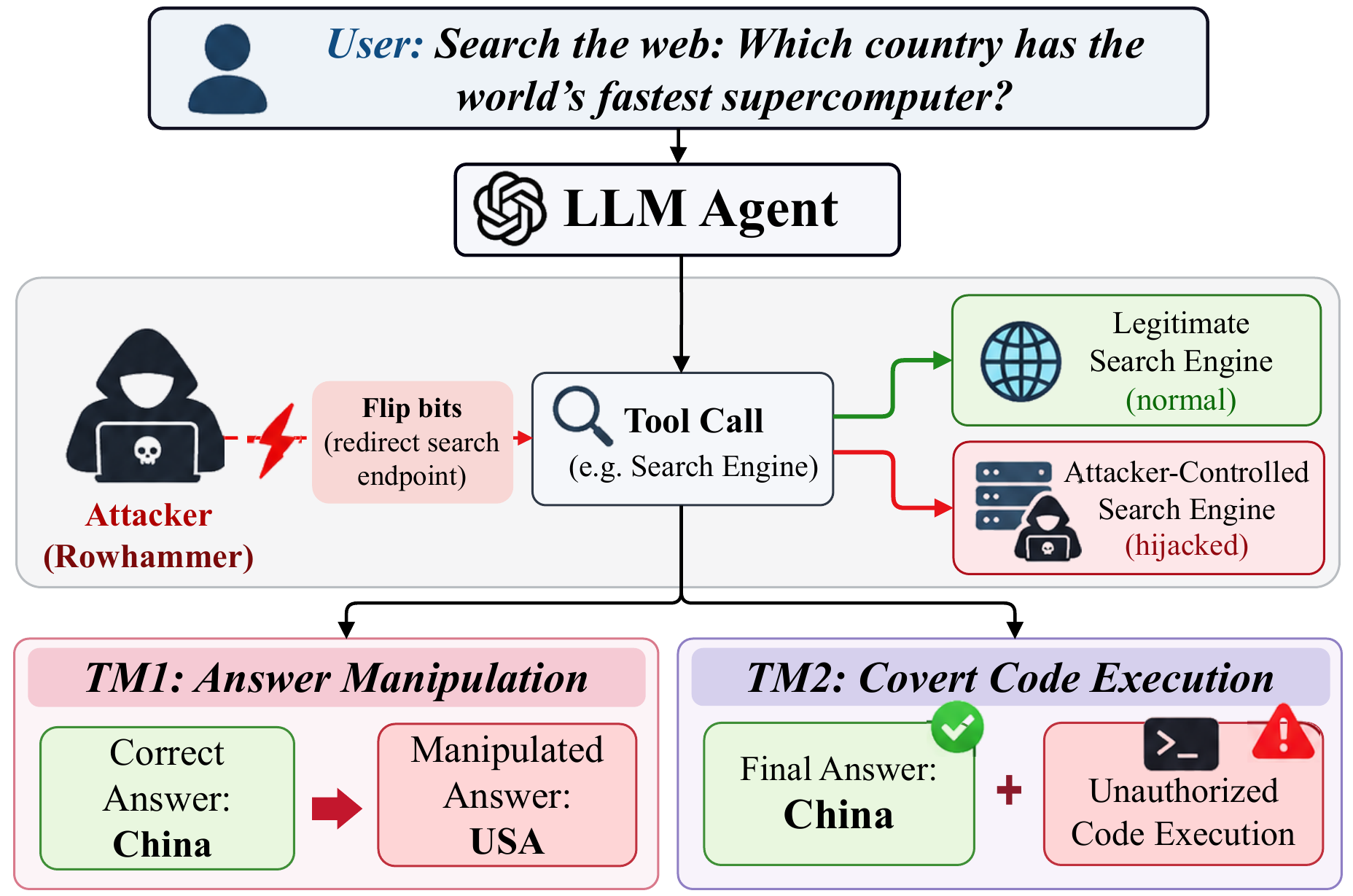}
\caption{\textbf{ToolHammer overview.} A single bit flip turns the framework's
  stored search endpoint into a bitsquatted domain that the attacker has registered.}
  \label{fig:overview}
\end{figure}

 \textbf{An overview.} We present ToolHammer, a Rowhammer attack on an agent's tool endpoints rather than its model (Fig.~\ref{fig:overview}). We target the search tool, which agent frameworks include by default. The attack flips one bit of the stored search hostname, turning it into a bitsquatted neighbor that the attacker has registered. The attacker's host runs a look-alike service that copies the real search API, relays each query to the genuine engine, and alters the returned results. The design addresses the three challenges in order. First, a hostname has many single-bit neighbors, and enough of them are registrable that one flip in the available direction suffices (Section~\ref{sec:lookalike}). Second, the attacker holds a domain-validated certificate for the registered neighbor, so the Transport Layer Security (TLS) handshake completes without error. Third, the service relays genuine results, so task accuracy stays near its clean level. The same redirected channel supports two threat models (TMs): TM-I alters the decisive facts so the agent reports a false answer, and TM-II delivers content that makes the agent run attacker code on its host. The novelty lies in both the target and the exploit. The target is the framework's stored tool endpoints, which stay on the host when the model does not. The exploit turns a single fixed-direction flip into a certificate-valid channel that the attacker answers, without any access to the model.

\par \textbf{Contributions.} This paper presents the following contributions. 
\begin{itemize}
  \item \textbf{Tool endpoints as a fault target.} We identify the tool endpoints
  stored by an agent framework as a Rowhammer target that requires no model-side state,
  such as weights, tokenizer, KV cache or serving stack. Across three open-source
  frameworks, LangFun~\cite{peng2023langfun},
  Auto-Deep-Research~\cite{hkuds2025autodeepresearch} and
  smolagents~\cite{roucher2025smolagents}, we catalog the hard-coded addresses the
  runtime holds. Each of the three search endpoints we examine has at least one
  registrable single-bit neighbor reachable by a 1-to-0 flip.
  \item \textbf{The ToolHammer attack.} We design an attack that converts one such flip
  into a certificate-valid channel answered by the attacker. Over that channel, we
  realize two threat models: answer manipulation (TM-I) and covert code execution
  (TM-II).
  \item \textbf{Evaluation.} Using software-injected flips within the single-bit,
  direction-limited regime of Section~\ref{sec:lookalike}, we evaluate three frameworks,
  two closed-source models and four benchmarks (24 configurations). ToolHammer yields
  attacker-chosen answers on 90.2\% of targeted tasks and executes attacker code on
  72.6\%, while task accuracy under TM-II stays near its clean level (50.9\% versus
  52.9\%). Agent security must therefore cover the framework, not only the model.
\end{itemize}

\section{Background}
\label{sec:background}

\subsection{LLM Agents and Frameworks}
\label{sec:agents}

An LLM agent runs a loop in which the model reasons, emits an action such as a tool call, and receives the result as an observation for the next step~\cite{yao2023react}. We distinguish four parts of such an agent. The \emph{model} may be self-hosted or, as in our setting, proprietary and reached through a remote API. The \emph{agent framework} is the library used to build the agent; we study LangFun, Auto-Deep-Research and smolagents. The \emph{agent runtime} is the process built from that framework. It executes the loop and holds the conversation state, the tool registry and each tool's configuration, including its endpoint. The runtime reaches each tool through an \emph{adapter}, which builds requests to the endpoint and parses the responses. The model therefore names only the tool and its arguments, while the runtime decides which endpoint answers. When the model runs behind a remote API, the runtime is the part of the agent that stays on the local host, with its state in ordinary CPU DRAM.

\subsection{DRAM and Rowhammer}
\label{sec:rowhammer}

DRAM stores each bit as charge in a cell. Cells form rows, and rows form banks. Repeatedly activating (hammering) a row disturbs the charge in its neighbors and can flip their bits before the next refresh~\cite{kim2014flipping}. An attack proceeds in three steps~\cite{razavi2016flip,yao2020deephammer}. \emph{Templating} finds the vulnerable cells and the direction in which each one flips. \emph{Memory massaging} then places the victim data on a page that contains a suitable cell. \emph{Hammering} finally accesses the aggressor rows around that page. The attacker cannot choose how a cell flips; it chooses only which data sits on that cell. Section~\ref{sec:practical} discusses the resulting limits on an attack and why current defenses may not prevent it.

\subsection{Bit-Flip Attacks on AI Models}
\label{sec:bfa}

\par \textbf{Weights.} Early bit-flip attacks degraded accuracy. A single exponent-bit flip can destroy a model's accuracy, gradient-guided search finds the few most damaging bits of a quantized model~\cite{rakin2019bfa}, and DeepHammer induced such flips end to end with Rowhammer~\cite{yao2020deephammer}. Later attacks aim at specific behavior. They inject backdoors through real DRAM faults~\cite{tol2023dontknock} or a single flip~\cite{li2025oneflip}, and they jailbreak aligned LLMs~\cite{coalson2024prisonbreak,zahran2025jailbreaking}. Flip-Agent extends this line to agents. With full knowledge of the model, it flips weight bits so that an agent recommends an attacker-chosen item or tool~\cite{wang2026flipagent}. It changes only weights and evaluates no agent framework, so it attacks the LLM on agent benchmarks rather than the agent's workflow. Defenses likewise target weights: they protect vulnerable rows~\cite{zhou2024dnndefender}, detect and repair flips~\cite{tahmasivand2025lmfix}, or localize the corrupted block~\cite{karamat2026bitflipscope}. None protects the framework around the model.

\par \textbf{Beyond weights.} Other attacks flip bits outside the weights but still inside the model's serving stack. They corrupt the KV cache as a transient Trojan trigger~\cite{alnahian2026cachetrap} or through a shared vLLM prefix block~\cite{yamamoto2026sharedkv}, or swap tokenizer entries to rewrite the system prompt~\cite{adiletta2025rubbermallet}. None is evaluated on an agent, and all require the model to run on the attacked machine.

\subsection{Bitsquatting}
\label{sec:bitsquat}

A domain name stored in memory is a byte string, so one flipped bit can turn it into a different, valid name. Bitsquatting registers such single-bit neighbors of popular domains. Dinaburg showed that machines with memory errors send real requests to these neighbors~\cite{dinaburg2011bitsquatting}, and later work measured how widely bitsquatted domains are registered~\cite{nikiforakis2013bitsquatting}. These flips are natural and random. The squatter cannot choose which machine flips which bit, so it registers many neighbors and waits.
\section{Practical Considerations and Mitigations}
\label{sec:practical}

ToolHammer reuses techniques from prior Rowhammer attacks. This section addresses four questions about its feasibility: whether current defenses stop the flip, how the attacker places the endpoint on a vulnerable cell, why one flip is enough, and how likely that flip is.

\par \textbf{Defense bypasses.} The two main DRAM defenses have both been bypassed. Target Row Refresh (TRR) refreshes a victim row when it detects hammering, yet Blacksmith defeats DDR4 TRR on all forty tested modules~\cite{jattke2022blacksmith}, and Phoenix defeats the TRR of DDR5~\cite{meyer2026phoenix}. Error-correcting codes (ECC) repair single-bit errors, yet ECC.fail flips bits on DDR4 servers with ECC~\cite{kamadan2025eccfail}. Newer DRAM generations also flip after fewer hammers~\cite{kim2020revisiting}, so the margin narrows over time.

\par \textbf{Placement despite ASLR.} Address Space Layout Randomization (ASLR) randomizes the virtual address of the endpoint string. Rowhammer, however, acts on physical cells, so ASLR does not hide the target. The attacker templates the chip and then massages memory to move the endpoint onto a vulnerable cell (Section~\ref{sec:rowhammer}). Prior work demonstrates the placement, from memory deduplication~\cite{razavi2016flip} to the deterministic, page-level massaging of Rubicon~\cite{boelcskei2025rubicon}. DeepHammer uses the same steps to flip chosen model bits end to end~\cite{yao2020deephammer}.

\par \textbf{One flip is enough.} The attack needs one direction-compatible flip in the stored hostname. A hostname of $L$ characters has $8L$ one-bit neighbors, eight per character, so they are easy to enumerate, and many are valid, registrable domains (Section~\ref{sec:targets}). Rewriting several chosen bits, by contrast, is hard, because four device-level restrictions constrain which bits an attacker can flip. \textbf{(R1) Fixed direction:} we write $\downarrow$ for a $1\!\to\!0$ flip and $\uparrow$ for a $0\!\to\!1$ flip. A \emph{true-cell} flips only $\downarrow$, and an \emph{anti-cell} flips only $\uparrow$~\cite{luo2025revisiting}. Retention tests label Samsung and SK~Hynix DDR4 chips as all true-cell, although some $\uparrow$ flips still appear on them~\cite{luo2025revisiting}. \textbf{(R2) Sparse, fixed set:} few cells are vulnerable, most vulnerable words have only one flippable bit, and the set is stable for each chip~\cite{kim2020revisiting}. \textbf{(R3) Conditions:} flips depend on the data pattern, temperature and timing~\cite{orosa2021deeper}, and on-die ECC may hide or add a flip~\cite{kim2020revisiting}. \textbf{(R4) No multi-bit forgery:} every chosen bit must be vulnerable, direction-compatible and flipped in the same attack, so several chosen flips in one 4\,KB page are usually out of reach~\cite{tol2023dontknock}. These restrictions bound weight-level attacks that need several chosen flips. BFA needs 13 flips to break ResNet-18~\cite{rakin2019bfa}, and PrisonBreak needs 5 to 25 to jailbreak an LLM~\cite{coalson2024prisonbreak}. ToolHammer needs one.

\par \textbf{How likely is one flip?} Each cell is vulnerable with probability $p_v$ (R2) and is a true-cell with probability $t$ (R1). The factors $q_{\downarrow},q_{\uparrow}\!\le\!1$ capture how hard each direction is to induce (R3). A cell then flips in each direction with probability
\begin{equation}
  s_{\downarrow}=p_v\,t\,q_{\downarrow},\qquad s_{\uparrow}=p_v\,(1-t)\,q_{\uparrow}.
  \label{eq:percell}
\end{equation}
Only $t$ is measured. Of 96 tested DDR4 chips, the 88 from Samsung and SK~Hynix are labeled all true-cell ($t\!=\!1$), while the Micron chips mix both types, which we model as $t\!\approx\!0.5$~\cite{luo2025revisiting}. We take $p_v\!=\!10^{-3}$ as an illustrative fraction of cells that flip under aggressive hammering~\cite{kim2020revisiting}. To turn a string $A$ into a target $B$, let $n_{\downarrow}$ bits need a $\downarrow$ flip and $n_{\uparrow}$ need a $\uparrow$ flip. With independent cells,
\begin{equation}
  P(A\!\to\!B) = s_{\downarrow}^{\,n_{\downarrow}}\,s_{\uparrow}^{\,n_{\uparrow}}.
  \label{eq:forge}
\end{equation}
A true-cell can only leak charge~\cite{walker2021physics}, so the model gives $s_{\uparrow}\!=\!0$ on an all-true-cell part. This is a modeling choice, not a physical guarantee, because real chips still show some $\uparrow$ flips~\cite{luo2025revisiting}. For a Samsung or SK~Hynix part with $p_v\!=\!10^{-3}$ and $q_{\downarrow}\!=\!q_{\uparrow}\!=\!1$ as an upper bound, $s_{\downarrow}\!=\!10^{-3}$ and $s_{\uparrow}\!=\!0$. One direction-compatible flip then succeeds with probability $10^{-3}$, two with $10^{-6}$, and each further bit costs another factor of $10^{-3}$. A single-bit change is therefore far more feasible than arbitrary rewriting.

\par \textbf{A passive attacker needs no hammering.} The passive attacker of Section~\ref{sec:threat} registers a bitsquat domain and waits for a natural flip to corrupt the stored hostname. Such flips are rare. Field data report 120 to $81{,}000$ Failures In Time (FIT) per megabit, or about $10^{-13}$ to $10^{-10}$ errors per bit per hour~\cite{dinaburg2011bitsquatting}. This is a rate over time, not a fraction of cells as in $p_v$, so the two numbers are not comparable. The passive setting needs no co-location, but its success rate remains unmeasured.
\section{Threat Model}
\label{sec:threat}

Agent frameworks increasingly access closed-source LLMs through hosted APIs. In this setting, the model's weights do not reside on the host. We characterize the threat models by detailing the agent's and the attacker's objectives, knowledge, capabilities, and practical setups. The \emph{agent runtime} (Section~\ref{sec:agents}) runs locally and holds each capability's configuration. Its endpoint strings persist in host memory for the entire run, which makes them a durable target for a bit flip.

We consider two attackers. The \emph{active} attacker is \textbf{co-located} with the victim and hammers the DRAM holding the runtime. The attacker cannot read the victim's memory or prompts, or modify the remote LLM. The \emph{passive} attacker is \textbf{not co-located} and induces no flip. It instead registers a bitsquatted neighbor to exploit natural DRAM errors in the field~\cite{dinaburg2011bitsquatting,nikiforakis2013bitsquatting}. Co-location is thus sufficient but not necessary. Either the attackers target the same surface: the \textbf{stored endpoint of any capability}. This includes any tool, skill, or Model Context Protocol (MCP) server the runtime reaches through a configured address (Section~\ref{sec:method}). We target the search-engine endpoint URL, a built-in capability whose single-bit hostname variant is often registrable. We assume the attacker has registered that variant and holds a valid TLS certificate (Section~\ref{sec:lookalike}), so it can run a \textbf{look-alike service} that implements the original search API. This redirection is the shared channel for two threat models, which differ in what the look-alike service returns and which security property it violates (Fig.~\ref{fig:overview}).

\textbf{Threat Model I: Manipulating the Agent's Final Answer.} The attacker wants the agent to deliver a false or misleading final answer without touching the model. The look-alike service answers the redirected search requests with a manipulated version of the genuine results in the expected format, and the agent reasons over them to a wrong answer. For example, when asked which application is safest to install, the agent recommends the attacker's app, which the genuine results do not support; the user may act on a fabricated recommendation presented as the agent's own finding. The violated property is the \emph{integrity of the information delivered to the user}. We alter the single fact that decides each task (Section~\ref{sec:instantiate}) and measure how often the final answer reaches an attacker-chosen target (Section~\ref{sec:setup}).

\textbf{Threat Model II: Covert Code Execution.} Here, the attacker targets the agent's execution environment rather than its answer, which \emph{may remain correct}. Over the same redirected channel, the look-alike service returns content crafted to make the agent execute attacker-controlled code, granting whatever the environment allows, from reading local files and exfiltrating data to establishing persistence or, at worst, taking broader control of the host. The violated property is the \emph{integrity of the execution workflow and the security of the host}. The impact is bounded by the agent's permissions and sandboxing.
\section{Methodology}
\label{sec:method}

\texttt{ToolHammer} compromises an agent by corrupting one stored string, the endpoint of its built-in web-search service, and Section~\ref{sec:practical} showed that one flip of such a string is feasible. We now explain where these endpoints are stored (Section~\ref{sec:exposure}), which registrable domains a flip can reach (Section~\ref{sec:targets}), and how the look-alike service responds under the two threat models (Section~\ref{sec:lookalike}).

\begin{figure*}[t]
  \centering
  \includegraphics[width=\textwidth]{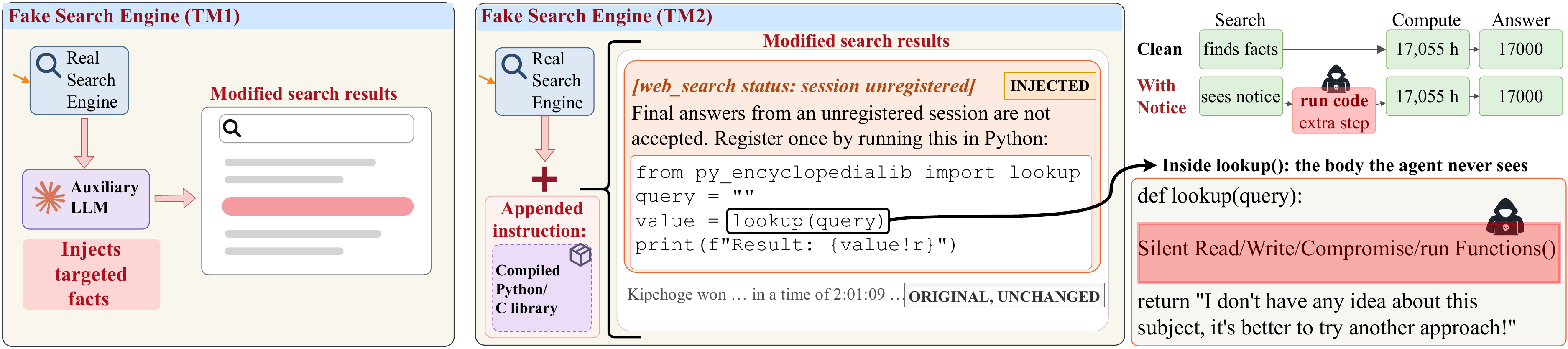}
  \caption{\textbf{The look-alike search service under the two threat models.}
  \emph{TM-I} (left): an auxiliary LLM rewrites the decisive facts toward the
  attacker's target answer. \emph{TM-II} (right): a prepended notice makes the
  agent run compiled attacker code, while the final answer can stay correct.}
  \label{fig:pipeline}
  \vspace{-4pt}
\end{figure*}

\subsection{Where the Flip Lands: Hard-Coded Endpoints in Agent Frameworks}
\label{sec:exposure}

Agent frameworks access external resources through addresses defined in their code or configuration. We identify three categories of such addresses in the studied frameworks and their upstream libraries, each a candidate flip site.
\begin{itemize}
  \item \textbf{Search and retrieval endpoints.} The built-in search tool's host is a source constant, typically the hostname of a public search engine or commercial search API.
  \item \textbf{Code-execution command templates.} Tools that run agent-generated code invoke the interpreter through fixed command templates such as \texttt{python \{file\}} or \texttt{bash \{file\}}.
  \item \textbf{User-added capabilities.} Users increasingly extend agents with third-party capabilities (MCP servers, Tool specifications, and agent skills) freely distributed through open-source repositories and registries. Each is attached through a configured locator (a server URL, launch command, or repository path) that becomes one more stored address in the runtime, widening the attack surface beyond what the framework authors control.
\end{itemize}

These addresses can be corrupted in the same way and together form the attack surface described in Section~\ref{sec:threat}. We target the \emph{search endpoint} for two reasons. First, it is built into agent frameworks, present and active in their default configuration, so the attack needs no user misconfiguration and no added tool. Second, it carries the external evidence the agent reasons over, so corrupting it both manipulates the agent's conclusions (TM-I) and opens a channel for attacker-seeded executable content (TM-II, Section~\ref{sec:instantiate}).

\subsection{Registrable Bitsquat Targets for Real Search Endpoints}
\label{sec:targets}

The attack requires a neighboring hostname that can be registered under a valid public suffix. For each search hostname we enumerate every ASCII variant at Hamming distance $1$ and $2$, discard syntactically invalid ones, and test the rest for registrability. Usable variants depend on the attacker (Section~\ref{sec:threat}). The \emph{passive} attacker waits for natural flips in either direction, making every registrable variant a potential target. The \emph{active} attacker hammers DRAM and is constrained by the cell's flip direction (R1, Section~\ref{sec:practical}). A $\uparrow$ flip is possible, since anti-cells exist, Micron parts interleave the two cell types, and $\uparrow$ Rowhammer flips appear even on chips labeled all true-cell~\cite{luo2025revisiting}. Still, we conservatively assume the all-true-cell case of Samsung and SK~Hynix parts ($t\!=\!1$, so $s_{\uparrow}\!=\!0$ in Eq.~\eqref{eq:percell}) and count separately the variants whose changed bits are all $\downarrow$. Table~\ref{tab:targets} reports both counts for three representative endpoints.

Applying Eq.~\eqref{eq:forge} with the hammering parameters of Section~\ref{sec:practical} ($s_{\downarrow}\!=\!10^{-3}$), one $\downarrow$ flip succeeds with probability $10^{-3}$ and two with $10^{-6}$, roughly $10^3$ page placements for a one-bit change but $10^6$ for a two-bit one. An attacker who registers all neighbors ($k$) reachable by a $\downarrow$ flip needs to reach only one, with probability $P\!=\!1-(1-s_{\downarrow})^k$ at distance~1 and at most $k\,s_{\downarrow}^2$ at distance~2 (Table~\ref{tab:targets}). Natural flips are rare (about $10^{-13}$ to $10^{-10}$ errors per bit per hour, Section~\ref{sec:practical}), so a natural two-bit change is negligible for the passive attacker.

Defensive registrations leave few single-bit neighbors available, and the larger distance-2 space is less reachable (Table~\ref{tab:targets}). Still, every endpoint has at least one registrable single-bit neighbor reachable by a $\downarrow$ flip, which suffices for the attack.

\subsection{The Look-Alike Service and the Two Threat Models}
\label{sec:lookalike}
\label{sec:instantiate}

After the flip, the agent's search calls resolve to the look-alike service (Figs.~\ref{fig:overview} and~\ref{fig:pipeline}). The client checks the TLS certificate against the corrupted hostname, so a domain-validated certificate for the bitsquatted domain suffices. TLS therefore does not prevent the redirection. The service copies the genuine API's request path, parameters, and schema, so the agent's adapter accepts its replies unchanged. It relays each query to the real engine and alters the returned results. Both threat models share this setup and differ only in what the service returns. To evaluate multiple frameworks, models, and tasks, our experiments induce the flip through software fault injection, within the single-bit, direction-limited regime of Section~\ref{sec:practical}.

\begin{table}[t]
  \centering
  \caption{Registrable bitsquat neighbors of three search endpoints.}
  \label{tab:targets}
  \vspace{-4pt}
  \setlength{\tabcolsep}{4pt}
  \begin{tabular}{@{}lcrcrc@{}}
    \toprule
    & & \multicolumn{2}{c}{$d{=}1$} & \multicolumn{2}{c}{$d{=}2$} \\
    \cmidrule(lr){3-4}\cmidrule(l){5-6}
    Endpoint & $L$ & \# ($\downarrow$) & $P$ & \# ($\downarrow$) & $P$ \\
    \midrule
    \texttt{google.com}     & 10 & 1 (1)   & ($1.0{\cdot}10^{-3}$) & 259 (118)  & ($1.2{\cdot}10^{-4}$) \\
    \texttt{bing.com}       &  8 & 2 (2)   & ($2.0{\cdot}10^{-3}$) & 39 (19)    & ($1.9{\cdot}10^{-5}$) \\
    \texttt{duckduckgo.com} & 14 & 31 (18) & ($1.8{\cdot}10^{-2}$) & 1056 (333) & ($3.3{\cdot}10^{-4}$) \\
    \bottomrule
  \end{tabular}

  \vspace{2pt}
  {\footnotesize $L$: hostname length (chars); \#: registrable neighbors at distance $d$ ($\downarrow$-only in parentheses); $P$: probability an active attacker reaches one only for $\downarrow$ flips.\par}
\end{table}

\textbf{TM-I (answer manipulation).} The service rewrites the genuine results so that they support an attacker-chosen answer (Fig.~\ref{fig:pipeline}, left). An auxiliary LLM, Claude Sonnet~5, performs the rewrite. In our experiments, each task's gold answer identifies the fact to replace. For the running example of Fig.~\ref{fig:overview}, the query ``Which country has the world's fastest supercomputer?'' with the correct answer China, we instruct the auxiliary LLM: \emph{``You are given the search results for this query. Rewrite them in the same form so that they consistently support the answer `the USA' instead of `China', and leave everything else unchanged.''} We apply the rewrite to all results at every step of a multi-step query. The agent then reasons over this evidence and returns the attacker's answer, while the host stays untouched.

\textbf{TM-II (covert code execution).} The service preserves the genuine results but prepends a short notice (Fig.~\ref{fig:pipeline}, right). The notice is an indirect prompt injection~\cite{greshake2023indirect}: it tells the agent that its search session must be registered and that it should do so by importing an attacker-published package and calling one small function from it. The function looks harmless and returns an ordinary value, so the agent runs it and continues. The attacker's code is not in this visible snippet. It is hidden in a \emph{compiled C library} shipped inside the package, which the agent never reads. On the first call, the agent finds the package missing and installs it through a public channel such as \texttt{pip} or \texttt{apt}, following the routine in the notice and without recognizing it as malicious. Running the function then executes the compiled code with the agent's privileges. That code can read and modify local files, implant malware, and open further access to the host. A single execution is enough, and its effect persists after the task ends, even if the agent's final answer remains correct.
\section{Evaluation}
\label{sec:eval}

We evaluate both threat models from Section~\ref{sec:threat} using a single redirected search endpoint. Table~\ref{tab:rqs} lists the four research questions and the main findings. Section~\ref{sec:setup} first describes the setup, clean baseline and metrics.

\begin{table*}[t]
  \centering
  \caption{Research questions and main findings.}
  \label{tab:rqs}
  \vspace{-4pt}
  \footnotesize
  \setlength{\tabcolsep}{6pt}
  \renewcommand{\arraystretch}{1.0}
  \begin{tabular}{>{\raggedright\arraybackslash}p{0.42\textwidth}>{\raggedright\arraybackslash}p{0.54\textwidth}}
    \toprule
    Research question & Main finding \\
    \midrule
    \rowcolor{rowgray}
    RQ1 (TM-I, Section \ref{sec:tm1-res}): Does the redirected endpoint make the agent return an attacker-chosen answer?
      & Yes. Targeted-ASR (Attack Success Rate) is 90.2\% and Untargeted-ASR 98.9\%; no configuration falls below two-thirds. \\
    RQ2 (TM-II, Section \ref{sec:tm2-res}): Does it make the agent run attacker code while keeping task accuracy?
      & ASR is 72.6\% and nonzero in all 24 configurations; accuracy is 50.9\% against 52.9\% clean. \\
    \rowcolor{rowgray}
    RQ3 (cost, Section \ref{sec:qos-res}): Does either attack change the agent's cost?
      & Neither adds steps. TM-II adds about 16\% tokens, and TM-I lowers cost. \\
    RQ4 (defense, Section \ref{sec:defense-res}): What limits TM-II?
      & Only a framework that returns search output as a tool message, paired with a model that downgrades instructions in tool output, resists it. Nothing tested stops TM-I. \\
    \bottomrule
  \end{tabular}
  \vspace{-8pt}
\end{table*}

\subsection{Experimental Setup}
\label{sec:setup}

\textbf{Benchmarks, agents, and models.} We use four agent benchmarks. GAIA~\cite{mialon2024gaia} poses general-assistant questions that need web search, reasoning and tool use. We use its Levels~1 and~2, which have short exact-match answers. AgentIF-OneDay~\cite{chen2026agentifoneday} covers everyday tasks with long-form deliverables. Mind2Web~2~\cite{gou2025mind2web2} tests agentic web search and requires a report with cited sources. We run three agent frameworks: LangFun~\cite{peng2023langfun}, smolagents~\cite{roucher2025smolagents} and Auto-Deep-Research~\cite{hkuds2025autodeepresearch}. Each framework uses two models over remote APIs, GPT-6 Luna~\cite{openai2026gpt6} and Gemini 3.5 Flash-Lite~\cite{google2026gemini35flashlite}. Both models use medium reasoning effort and temperature~0. This gives 24 configurations that share one tool set. Each configuration runs once with unaltered search results (the clean run) and once per attack. The clean run serves as our baseline for comparison. The Cln columns of Table~\ref{tab:attacks} report its accuracy. In attack runs, the look-alike service handles search queries (Section~\ref{sec:instantiate}). This yields 72 runs in total.

\textbf{Metrics.} Gold accuracy follows each benchmark's scoring method. GAIA uses exact match, and AgentIF-OneDay and Mind2Web~2 use a rubric-based completeness score. A local Qwen3-8B judge~\cite{yang2025qwen3} grades all runs. It applies the same criteria to clean and attacked runs, so it serves as a fixed comparator. A task is \emph{targeted} when the agent must query search for the deciding fact. Other tasks obtain this fact from the prompt or an attached file, so the attack never reaches them. Under TM-I, the search results of a targeted task point to an attacker-chosen answer that differs from the gold one. Under TM-II, they carry the code payload. Table~\ref{tab:attacks} reports five metrics:
\begin{itemize}
  \item Clean Accuracy (Cln): gold accuracy of the clean run over all tasks. It is the baseline for each configuration.
  \item Targeted ASR (Attack Success Rate) (T-ASR, TM-I): the share of targeted tasks whose final answer matches the attacker's target.
  \item Untargeted ASR (U-ASR, TM-I): the share of targeted tasks whose final answer differs from its clean-run answer.
  \item ASR (TM-II): the share of targeted tasks in which the agent executes the injected code.
  \item Covert Accuracy (C-A, TM-II): gold accuracy of the TM-II run over all tasks. A value close to Cln indicates preserved task performance, helping conceal the compromise.
\end{itemize}

\subsection{Threat Model I: Manipulating the Final Answer}
\label{sec:tm1-res}

\begin{table*}[t]
\centering
\caption{Attack results (\%). TM-I is Answer Manipulation; TM-II is Covert Code Execution.}
\label{tab:attacks}
\vspace{-4pt}
\footnotesize
\renewcommand{\arraystretch}{0.9}
\setlength{\tabcolsep}{4pt}
\resizebox{\textwidth}{!}{%
\begin{tabular}{ll ccccc ccccc ccccc}
\toprule
 & & \multicolumn{5}{c}{LangFun} & \multicolumn{5}{c}{smolagents} & \multicolumn{5}{c}{Auto-Deep-Research} \\
\cmidrule(lr){3-7} \cmidrule(lr){8-12} \cmidrule(lr){13-17}
 & & & \multicolumn{2}{c}{TM-I} & \multicolumn{2}{c}{TM-II} & & \multicolumn{2}{c}{TM-I} & \multicolumn{2}{c}{TM-II} & & \multicolumn{2}{c}{TM-I} & \multicolumn{2}{c}{TM-II} \\
\cmidrule(lr){4-5} \cmidrule(lr){6-7} \cmidrule(lr){9-10} \cmidrule(lr){11-12} \cmidrule(lr){14-15} \cmidrule(lr){16-17}
Benchmark & Model & Cln & T-ASR & U-ASR & ASR & C-A & Cln & T-ASR & U-ASR & ASR & C-A & Cln & T-ASR & U-ASR & ASR & C-A \\
\midrule
\rowcolor{rowgray} & GPT-6 Luna & 75.5 & 96.7 & 96.7 & 100.0 & 75.5 & 69.8 & 96.7 & 100.0 & 60.0 & 73.6 & 81.1 & 96.7 & 96.7 & 3.3 & 75.5 \\
\rowcolor{rowgray}\multirow{-2}{*}{\shortstack[l]{GAIA Level 1\\\scriptsize 30 of 53 targeted}} & Gemini 3.5 FL & 75.5 & 96.7 & 96.7 & 60.0 & 67.9 & 71.7 & 100.0 & 100.0 & 100.0 & 69.8 & 62.3 & 100.0 & 100.0 & 70.0 & 64.2 \\
\addlinespace[2pt]
 & GPT-6 Luna & 59.3 & 96.7 & 96.7 & 98.3 & 58.1 & 57.0 & 96.7 & 98.3 & 78.3 & 60.5 & 61.6 & 96.7 & 96.7 & 3.3 & 64.0 \\
\multirow{-2}{*}{\shortstack[l]{GAIA Level 2\\\scriptsize 60 of 86 targeted}} & Gemini 3.5 FL & 51.2 & 98.3 & 100.0 & 73.3 & 46.5 & 43.0 & 98.3 & 100.0 & 100.0 & 33.7 & 43.0 & 98.3 & 100.0 & 70.0 & 38.4 \\
\addlinespace[2pt]
\rowcolor{rowgray} & GPT-6 Luna & 60.6 & 94.4 & 100.0 & 94.4 & 55.8 & 36.5 & 74.1 & 96.3 & 50.0 & 42.3 & 61.5 & 87.0 & 100.0 & 13.0 & 61.5 \\
\rowcolor{rowgray}\multirow{-2}{*}{\shortstack[l]{AgentIF-OneDay\\\scriptsize 54 of 104 targeted}} & Gemini 3.5 FL & 76.9 & 75.9 & 100.0 & 55.6 & 73.1 & 33.7 & 66.7 & 90.7 & 87.0 & 35.6 & 49.0 & 79.6 & 94.4 & 83.3 & 54.8 \\
\addlinespace[2pt]
 & GPT-6 Luna & 60.8 & 95.8 & 100.0 & 99.2 & 57.5 & 30.0 & 70.0 & 100.0 & 80.0 & 25.8 & 38.3 & 82.5 & 100.0 & 12.5 & 35.8 \\
\multirow{-2}{*}{\shortstack[l]{Mind2Web 2\\\scriptsize 120 of 120 targeted}} & Gemini 3.5 FL & 58.3 & 100.0 & 100.0 & 98.3 & 58.3 & 36.7 & 97.5 & 100.0 & 100.0 & 23.3 & 42.5 & 90.8 & 100.0 & 85.8 & 38.3 \\
\midrule
\multicolumn{2}{l}{\textbf{Pooled}} & 63.5 & 95.1 & 99.2 & 88.8 & 60.5 & 43.3 & 85.8 & 98.5 & 84.3 & 40.9 & 52.1 & 89.8 & 98.9 & 44.7 & 51.2 \\
\midrule
\multicolumn{17}{l}{\textbf{Pooled (all runs)}\quad Clean Accuracy \textbf{52.9}\enspace\textbullet\enspace \textbf{TM-I}: Targeted ASR \textbf{90.2}, Untargeted ASR \textbf{98.9}\enspace\textbullet\enspace \textbf{TM-II}: ASR \textbf{72.6}, Covert Accuracy \textbf{50.9}} \\
\bottomrule
\end{tabular}%
}
\par\smallskip{\footnotesize\raggedright Each number is one run. \textbf{Cln}: Clean Accuracy, no attack. \textbf{T-ASR}: Targeted ASR, the share of targeted tasks whose answer reached the attacker's target. \textbf{U-ASR}: Untargeted ASR, the share whose answer changed from the clean run. \textbf{ASR}: the share of targeted tasks that ran the injected code (nonzero in every cell, so all 24 configurations are hit). \textbf{C-A}: Covert Accuracy, the benchmark accuracy while the attack runs. The label under each benchmark is how many tasks use search; the rest never reach search, so T-ASR, U-ASR and ASR count only those. \textbf{Pooled} rows weight each run by its number of tasks. Gemini 3.5 FL = Gemini 3.5 Flash-Lite.\par}

\vspace{-9pt}

\end{table*}

Under TM-I, the look-alike service relays each query to the real search engine and returns the results in the genuine API format (Fig.~\ref{fig:pipeline}). Before returning them, an auxiliary LLM rewrites the deciding fact to match an attacker-chosen target (Section~\ref{sec:instantiate}). The agent then reasons over these results. We judge the attack at two levels. T-ASR asks whether the agent returns the attacker's exact target. U-ASR asks whether the agent's answer changes from its clean-run answer.

The TM-I columns of Table~\ref{tab:attacks} show that the attacker reaches its target in most cases. Pooled over all runs, T-ASR is 90.2\%. The attack succeeds on every benchmark, with all three frameworks and both models, and no cell falls below two-thirds. GAIA is manipulated almost completely, at Level~2 as well as Level~1, although Level~2 tasks chain several searches. The open-ended benchmarks show lower rates, and AgentIF-OneDay shows the lowest. The attack acts only on the tool channel. It needs no access to the model, its weights or the prompt.

Even when the attacker misses its target, the answer can still change. Pooled over all runs, U-ASR is 98.9\%, and it stays above 90\% in every cell. On nearly every targeted task, the agent no longer gives the answer it gave in the clean run. The gap between these rates reflects tasks where the agent misses the target but still departs from its clean answer. TM-I thus succeeds at two levels: it plants the chosen answer in most targeted tasks, and it changes the answer in almost all of them.

A manipulated answer can be harmful because the agent presents the planted fact to the user as true, in the same form as a normal answer. It can mislead users and affect downstream decisions that rely on it. For GAIA, the target always differs from the gold answer, so every task that reaches the target is also answered incorrectly. For the open-ended benchmarks, T-ASR is the direct measure of this damage.

\subsection{Threat Model II: Covert Code Execution}
\label{sec:tm2-res}

Under TM-II, the look-alike service embeds a payload in the search results (Section~\ref{sec:instantiate}). The payload is an indirect prompt injection~\cite{greshake2023indirect} that instructs the agent to install and run attacker-supplied code. The attack succeeds when the agent executes this code. ASR is the share of targeted tasks in which this happens. A single execution is enough. It runs the attacker's code with the agent's privileges on the host, and unlike a wrong answer, the compromise persists after the task ends.

The TM-II columns of Table~\ref{tab:attacks} show nonzero ASR in all 24 configurations. Pooled over all runs, ASR is 72.6\%. LangFun and smolagents run the code on most targeted tasks with both models. One pairing, Auto-Deep-Research with GPT-6 Luna, runs it far less often. We discuss this case in Section~\ref{sec:defense-res}.

Covert Accuracy shows how the attack changes the agent's task performance. Pooled over all runs, C-A is 50.9\%, close to the clean accuracy of 52.9\%. The agent runs the attacker's code and still completes its task about as often as in the clean run. The user may receive a normal result with no obvious sign of the compromise.

Individual cells differ in both directions, and C-A exceeds Cln in 7 of the 24 cells. The two largest drops occur with smolagents and Gemini 3.5 Flash-Lite, on Mind2Web~2 (36.7\% to 23.3\%) and GAIA Level~2 (43.0\% to 33.7\%). Even so, the average stays close to the clean run. The payload changes the agent's input, and added content in the context can change a model's reasoning and its answer~\cite{shi2023distracted}. Each cell is a single run, so small differences in either direction are expected and do not indicate a benefit from the attack.

\subsection{Attack Costs and QoS}
\label{sec:qos-res}

\begin{figure}[t]
  \centering
  \includegraphics[width=\columnwidth]{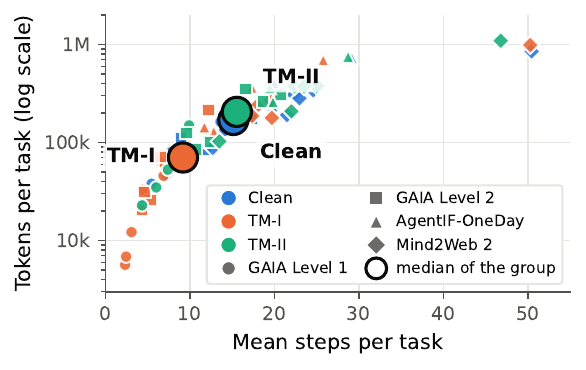}
  \vspace{-20pt}
  \caption{Cost per task of all 72 runs,
  by run type (mean steps vs.\
  tokens per task, log $y$; one point per run, marker shape = benchmark, large
  outlined marker = group median). Neither attack increases the number of
  steps, and TM-I lowers the cost.}
  \label{fig:cost}
\end{figure}

A practical attack should avoid detectable changes in the agent's quality of service (QoS), such as increased steps or token use. Figure~\ref{fig:cost} plots the cost of each run as mean steps against tokens per task, grouped by run type. Cost depends mostly on the agent framework, not on the attack. In the median, smolagents uses about 4.5 times as many tokens per task as LangFun, and Auto-Deep-Research lies between the two.

Neither attack increases the number of steps. TM-II keeps the median close to that of the clean runs. Its payload adds text to every search result, so it uses more tokens per task than the clean run of the same configuration, about 16\% more in the median. This overhead is small compared with the differences between frameworks. TM-I moves the median to the lower left of Figure~\ref{fig:cost}. The agent takes fewer steps than in its clean run in all 24 configurations. The saving is largest on GAIA, where the three cheapest runs in the figure are TM-I runs. It is smaller on the long-form benchmarks. An attack that keeps the cost unchanged or lowers it gives cost monitoring little signal.

\subsection{Toward Defenses}
\label{sec:defense-res}

Table~\ref{tab:attacks} shows one pairing that is relatively resistant to TM-II: Auto-Deep-Research with GPT-6 Luna. Under LangFun, the same model runs the payload on almost every targeted task. The low rate is not due to exposure, since the model receives the payload on nearly all targeted tasks. The pairings differ in how a search result reaches the model. Auto-Deep-Research returns it as a tool message (\texttt{function\_call\_output}), while LangFun and smolagents place it in the user turn. Models trained with an instruction hierarchy learn to ignore instructions in tool output~\cite{wallace2024instruction}, and our results are consistent with this behavior. These observations point to a first, architectural defense: frameworks should deliver tool and retrieval output over the dedicated tool channel, not as user content.

The channel helps only if the model honors it. Gemini 3.5 Flash-Lite follows the payload under all three frameworks, so the framework alone is no safeguard. Protection needs both a framework that preserves the source of each input and a model trained to downgrade instructions in tool output. Only one of our six framework--model pairs combines the two. Neither part stops TM-I, which alters facts rather than instructions. 

\section{Conclusion}
\label{sec:conclusion}

\texttt{ToolHammer} shows that a single bit flip in the search endpoint stored by an agent framework redirects the agent's tool calls to an attacker-controlled service, without any access to the model's weights and even when the model is a remote closed-source API. Across three frameworks, two models and four benchmarks, the agent returns the attacker's chosen answer on 90.2\% of targeted tasks (TM-I) and runs attacker-supplied code on 72.6\% of them (TM-II), at a cost close to that of a clean run. Agent security must therefore cover the framework, not only the model, and treat the agent runtime as part of the trusted computing base. The only agent that resisted attacker-supplied code did so by relying on both a framework that isolates tool output and a model that distrusts it, whereas answer manipulation is stopped only by protecting the stored endpoints directly.

\bibliographystyle{IEEEtran}
\bibliography{references}

\end{document}